\documentclass[conference]{IEEEtran}
\IEEEoverridecommandlockouts

\usepackage{cite}
\usepackage{amsmath,amssymb,amsfonts}
\usepackage{amsthm}
\usepackage{algorithmic}
\usepackage{graphicx}
\usepackage{booktabs}
\usepackage{tabularx}
\usepackage{textcomp}
\usepackage{xcolor}
\usepackage{tikz}
\usetikzlibrary{arrows.meta,positioning,decorations.pathreplacing,calc}
\usepackage{url}
\usepackage[hidelinks]{hyperref}

\newcolumntype{Y}{>{\raggedright\arraybackslash}X}

\def\BibTeX{{\rm B\kern-.05em{\sc i\kern-.025em b}\kern-.08em
    T\kern-.1667em\lower.7ex\hbox{E}\kern-.125emX}}

\newcommand{\todo}[1]{}
\newcommand{\note}[1]{}

\newcounter{findingctr}
\newcommand{\finding}[1]{%
  \par\smallskip\noindent\refstepcounter{findingctr}%
  \fcolorbox{black!55}{black!6}{\parbox{\dimexpr\columnwidth-2\fboxsep-2\fboxrule\relax}{%
  \textbf{Finding \thefindingctr:}~\itshape #1}}\par\smallskip}

\theoremstyle{plain}
\newtheorem{principle}{Principle}
\newtheorem{theorem}{Theorem}
\newtheorem{proposition}{Proposition}
\newtheorem{observation}{Observation}
\newtheorem{corollary}{Corollary}
\theoremstyle{definition}

\begin{document}

\title{Bitcoin MEV at the Weakest Link: Measuring and Demonstrating\\
Taproot Script-Path Reuse on Mainnet}

\author{\IEEEauthorblockN{Aaron Zhang, Baixing Liu, Ramble Lan}}

\maketitle

\begin{abstract}
Bitcoin is widely believed to have almost no maximal extractable value (MEV).
In this work, we show that Taproot has introduced a real, yet overlooked, MEV
surface on Bitcoin. A Taproot address hides several spending rules and reveals
only the one it uses on its first spend. If that rule needs no signature, anyone
can take every coin at the address, now and in the future. The address is
therefore only as safe as its weakest rule, yet no prior work has measured this
risk. We study the problem end to end. A node-verified census shows that
``anyone-can-spend'' is the norm (99.99\% of addresses with a signature-free
reveal), yet balances at these addresses are near zero. This is not safety but survivorship
bias, because any value above a small economic threshold is swept as soon as it
appears. A live mainnet experiment confirms this. An autonomous bot swept our
exposed funds within minutes, while identical code on the signet test network
stayed untouched. We also build an auditor that flags at-risk addresses from
public data alone. Bitcoin is therefore not MEV-free, and future Bitcoin
covenant designs should account for this reveal-driven reuse surface.
\end{abstract}


\section{Introduction}\label{sec:intro}
Maximal-extractable value (MEV) is the profit an actor draws from a privileged
position in the transaction supply chain. It comes from reordering, inserting,
or front-running pending transactions, or from acting on what those transactions
themselves disclose. MEV reshaped how we reason about Ethereum
\cite{daian20,qin22}.
Bitcoin is usually placed outside this picture: a UTXO model \cite{nakamoto08},
no global mutable state, limited scripting. We argue the opposite for one deployed surface
created by Taproot \cite{bip340,bip341,bip342}.

A Pay-to-Taproot output commits to a Merkleized tree of spending conditions
(``leaves'') and reveals only the leaf used. A leaf is \emph{weak} when it is an
anyone-can-spend script, or a hashlock whose preimage the witness publishes. The
first script-path spend of such a leaf publishes its script and control block
permanently. The control block is UTXO-independent and a no-signature leaf
re-authorizes nothing, so once revealed anyone can spend any UTXO at the address
by changing only the outpoint. In the public mempool that reveal is also a
front-running target under full-RBF \cite{corefullrbf}. The race for the reveal
is MEV in the ordering sense. The capability it leaves behind is a second
extraction channel, scoped to the UTXO and needing no ordering privilege at all.

\paragraph*{Gap}
Prior Bitcoin-script measurement predates Taproot and works at the
output/transaction level \cite{meiklejohn13,bartoletti17,kalodner20,atzei18};
MEV is studied on Ethereum \cite{daian20,eskandari19,torres21,zhou21}. To our
knowledge no work \emph{measures, demonstrates, models, and defends} the
Taproot weakest-link surface together. A static census of that surface is also
easily misread as ``safe'' when it is merely already-swept.

\paragraph*{This paper}
To fill this gap we conduct the first study that closes the loop
\textbf{measure $\rightarrow$ model $\rightarrow$ demonstrate $\rightarrow$
defend} on this surface, at scale (119.6M in-window script-path spends; a live
mainnet experiment). Our contributions:
\begin{enumerate}
  \item \textbf{Measurement} (\S\ref{sec:measure}): the first large-scale,
  node-verified census of the weakest-link condition, with two methodological
  corrections (\emph{vin-level attribution}, \emph{provable-spendability
  tiering}) and an open Scanner$\rightarrow$Dataset$\rightarrow$Research
  pipeline (released, anonymized for review).
  \item \textbf{Model and economics} (\S\ref{sec:model}):
  reveal-history-dependent security, an owner-unspendability result (an economic
  proposition and its strict fee-auction proof), and a value floor that reframes
  the near-empty census as a \emph{sieve}.
  \item \textbf{Live demonstration} (\S\ref{sec:demo}): an itemized,
  independently verifiable record of eight mainnet spends---three taken by a
  real adversary---with a signet control, plus an anatomy of the bot as a
  Bitcoin MEV searcher and a timelock paradox.
  \item \textbf{Defense} (\S\ref{sec:defense}): an auditing tool that flags
  every burned address in our experiment from public data alone.
\end{enumerate}

\section{Background}\label{sec:background}
\subsection{Taproot script paths}\label{sub:taproot}
A P2TR output encodes $Q = P + t\cdot G$ with
$t = H_{\mathrm{TapTweak}}(P \,\|\, \text{merkle\_root})$, building on {SegWit}'s
versioned witness scripts \cite{bip141}. A \emph{key-path} spend supplies a
single Schnorr signature \cite{bip340} (optionally aggregated, e.g.\ via MuSig2
\cite{nick21musig2}) and reveals no script; a \emph{script-path} spend reveals
one leaf's tapscript
plus a control block ($P$, leaf-version/parity byte, Merkle path) and is
irreversible once confirmed. Two facts drive the paper: the control block is
UTXO-independent, and a no-signature leaf re-authorizes nothing UTXO-specific.

\subsection{Weakest-link principle}\label{sub:principle}
\begin{principle}[Weakest link]\label{prin:wl}
The effective security of a P2TR UTXO at time $t$ is the minimum authorization
strength over all spending paths revealed on-chain prior to $t$.
\end{principle}
This motivates leaf-level, not output-type-level, analysis; whether a weak link
carries economic risk is the empirical question of \S\ref{sec:measure}.

\subsection{Authorization and exploitability}\label{sub:spectrum}
Leaves fall into five classes: \emph{signature-gated}; \emph{conditional} (hashlock/timelock, not
anyone-can-spend and reuse-safe); \emph{anyone-can-spend} (no gate);
\texttt{OP\_SUCCESSx} (consensus-valid but non-standard to relay); and
\emph{unspendable}. Exploitability has three tiers: (1) consensus-valid; (2)
standard-mempool-relayable and fee-market-contestable---\emph{the MEV tier};
(3) consensus-valid but non-standard, out-of-band only. Our targets are tier
(2); \texttt{OP\_SUCCESSx} is tier (1)/(3) only.

\subsection{Motivating example}\label{sub:motivating}
Consider a four-leaf P2TR address whose leaf~0 is a hashlock
\texttt{OP\_SHA256 <h> OP\_EQUALVERIFY OP\_TRUE} on the dictionary word
\texttt{"helloworld"}, the other leaves being a 2-of-2 multisig, a CSV timelock,
and a single-key path. Before any spend the tree looks strong: leaf~0 is hidden
inside the Merkle commitment and the address is indistinguishable from a
key-path-only output.

The first script-path spend of leaf~0 must publish the witness
\texttt{[<preimage>,<tapscript>,<control\_block>]}; the literal bytes for our
address appear in \S\ref{sub:witness}. Three facts then combine: (i) the preimage
is in plain sight; (ii) the tapscript carries no signature, so it commits to
nothing UTXO-specific; and (iii) the control block is byte-for-byte identical for
every output of the address. Hence \emph{anyone} can spend any other UTXO at the
same address by replaying these three items and changing only the outpoint. We
record exactly this reuse on mainnet in \S\ref{sec:demo}: an output we intended
for the CSV path was taken through leaf~0.

\section{Measuring the Static Surface}\label{sec:measure}
\subsection{Data collection}\label{sub:pipeline}
\begin{figure}[t]\centering
\begin{tikzpicture}[
  font=\scriptsize,
  node distance=2.4mm,
  stage/.style={draw,rounded corners=2pt,align=left,text width=72mm,
                inner sep=3.2pt,fill=black!5,line width=0.4pt},
  arr/.style={-{Stealth[length=2mm]},line width=0.7pt},
]
\node[stage] (node) {\textbf{Bitcoin Core full node}\\
  {\tiny\itshape synchronized; RPC \texttt{getblock} / \texttt{gettxout} / \texttt{getrawtransaction}}};

\node[stage,below=of node] (scan) {\textbf{Scanner}\\
  {\tiny per input: parse witness $+$ prevout \texttt{scriptPubKey}; detect
   script-path by control-block structure (first byte \texttt{0xc0}/\texttt{0xc1},
   length $33{+}32k$); rebuild tapscript $+$ control block and recompute the
   tagged tapleaf hash; resolve the canonical (non-witness) txid}};

\node[stage,below=of scan] (data) {\textbf{Dataset (SQLite)}\\
  {\tiny table \texttt{script\_path\_events}, idempotent key
   \texttt{network:txid:vin\_index}; \texttt{scan\_runs} records node version /
   scanner commit / chain tip}};

\node[stage,below=of data] (research) {\textbf{Research}\\
  {\tiny (i) guard detection (signature-gated vs.\ gateless);
   (ii) provable-spendability tiering (opcode interpreter);
   vin-level attribution of the reveal input's prevout lineage}};

\node[stage,below=of research] (census) {\textbf{Balance census}\\
  {\tiny \texttt{scantxoutset} over the live UTXO set $\rightarrow$
   standing exposure}};

\draw[arr] (node)     -- (scan);
\draw[arr] (scan)     -- (data);
\draw[arr] (data)     -- (research);
\draw[arr] (research) -- (census);
\end{tikzpicture}
\caption{The end-to-end measurement pipeline. A synchronized full node feeds a
Scanner that, per input, parses the witness and prevout, identifies script-path
spends by control-block structure, and verifies the tapleaf hash. Events persist
to an idempotent dataset. Research then applies guard detection,
provable-spendability tiering, and vin-level attribution, and a balance census
over the live UTXO set yields the standing exposure.}\label{fig:pipeline}
\end{figure}
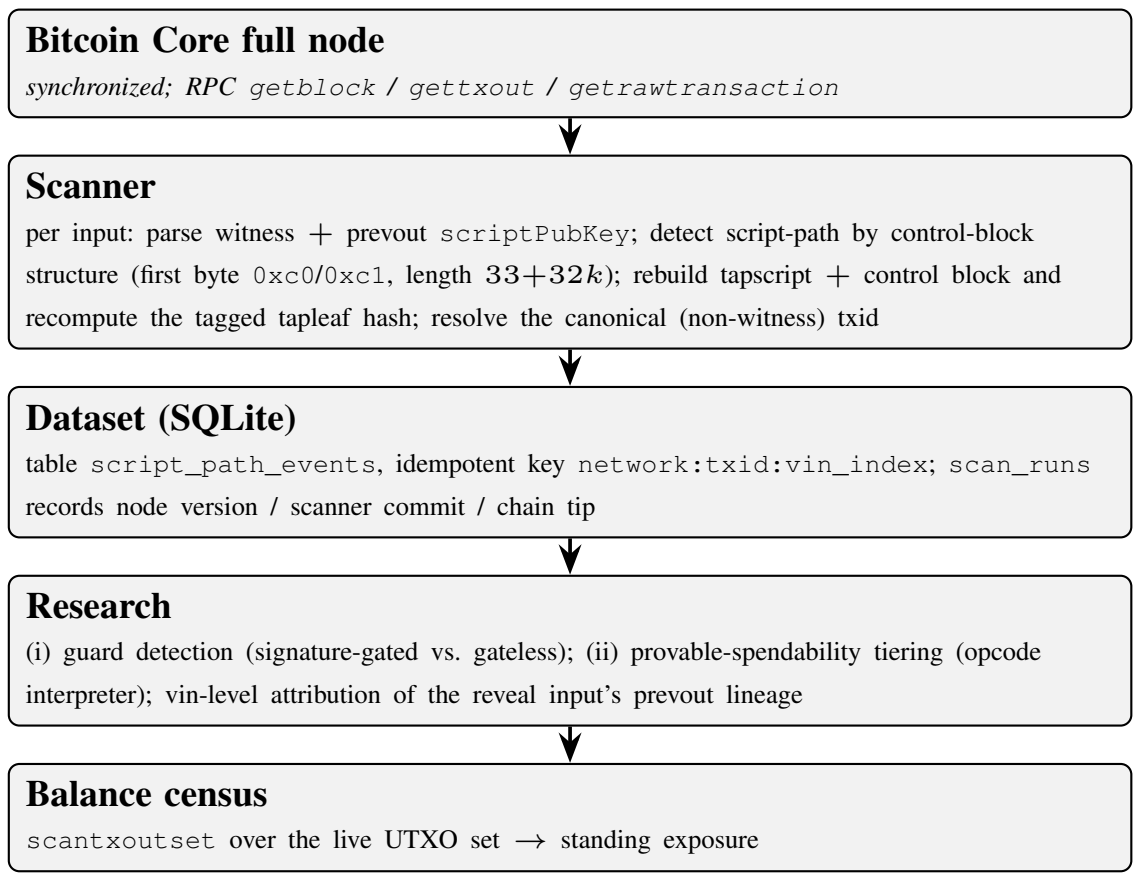

An open, reproducible Scanner$\rightarrow$Dataset$\rightarrow$Research pipeline
extracts Taproot script-path events from a synchronized Bitcoin Core full node
over its RPC interface. For each input the Scanner retrieves the witness stack
and prevout scriptPubKey, identifies script-path witnesses by control-block
structure (first byte \texttt{0xc0}/\texttt{0xc1}; length $33{+}32k$),
reconstructs the tapscript and control block, and recomputes the tagged tapleaf
hash for integrity. It also resolves the canonical (non-witness) txid, so every
sample is independently verifiable on public explorers. Events persist to a database keyed idempotently by
\texttt{network:txid:vin\_index} (so re-scans do not double-count), with a
\texttt{scan\_runs} table recording node version, scanner commit, chain tip, and
timing. Our analysis window is mainnet blocks 709{,}635--940{,}065; the scanner
runs to the live tip (block 954{,}015; 123{,}169{,}390 spends).
Fig.~\ref{fig:pipeline} sketches it end to end.

\subsection{Classification methodology}\label{sub:classify}
Two phases: (i) \emph{guard detection} separates signature-gated (a
checksig-family opcode \emph{executed}, plus a signature-shaped witness item)
from non-signature-gated; (ii) \emph{provable-spendability tiering} recovers
each template's raw tapscript and runs an opcode-correct interpreter (skips push
data, tracks constants, evaluates constant \texttt{OP\_IF}) to assign each
template exactly one tier (Fig.~\ref{alg:classify},
Table~\ref{tab:tierdef}). The first two tiers together
constitute the provable anyone-can-spend population; we keep them separate so the
rigor is explicit---the strong claim needs no witness, the practical one needs
only an attacker-chosen witness carrying no secret.

\begin{table}[t]
\caption{Provable-spendability tiers assigned by the opcode-correct interpreter.}
\label{tab:tierdef}\centering\footnotesize
\begin{tabularx}{\columnwidth}{@{}lY@{}}
\toprule
\textbf{Tier} & \textbf{Meaning}\\ \midrule
anyone-can-spend & Provably true from an empty stack (e.g.\ \texttt{OP\_1}).\\
acs (spender-supplied) & No gate; valid once the spender pushes one witness item (e.g.\ \texttt{OP\_FALSE OP\_IF\dots ENDIF} envelopes).\\
conditional hashlock & Requires a hash preimage.\\
conditional timelock & Requires \texttt{OP\_CLTV}/\texttt{OP\_CSV}.\\
\texttt{OP\_SUCCESSx} & Consensus-valid unconditionally, but non-standard to relay.\\
unspendable & Cannot validate (e.g.\ top-level \texttt{OP\_RETURN}).\\
needs-review & Uses an opcode we do not model; conservatively \emph{not} counted as anyone-can-spend.\\
\bottomrule
\end{tabularx}
\end{table}

\begin{figure}[t]
\footnotesize
\begin{algorithmic}[1]
\REQUIRE tapscript bytes $S$ of a revealed leaf (grouped by tapleaf hash)
\ENSURE guard flag and one spendability tier
\STATE $\textit{guard}\gets\textsc{false}$;\ $i\gets 0$ \COMMENT{Phase 1: guard detection}
\WHILE{$i<|S|$}
  \STATE $op\gets S[i]$;\ $i\gets i+1$
  \IF{$op$ is a push opcode}
     \STATE advance $i$ past its data \COMMENT{a checksig \emph{byte} here is never executed}
  \ELSIF{$op$ executes \texttt{CHECKSIG(VERIFY)}, \texttt{CHECKSIGADD}, or \texttt{CHECKMULTISIG(VERIFY)}}
     \STATE $\textit{guard}\gets\textsc{true}$
  \ENDIF
\ENDWHILE
\IF{$\textit{guard}$}
  \RETURN signature-gated
\ENDIF
\STATE interpret $S$ opcode-correctly: skip push data, track constants, fold constant \texttt{OP\_IF} \COMMENT{Phase 2: tiering}
\IF{$S$ is true from the empty stack}
  \RETURN anyone-can-spend (provable)
\ELSIF{$S$ succeeds with one secret-free spender item}
  \RETURN acs (spender-supplied)
\ELSIF{$S$ needs a hash preimage or a timelock}
  \RETURN conditional
\ELSIF{$S$ contains \texttt{OP\_SUCCESSx}}
  \RETURN \texttt{OP\_SUCCESSx}
\ELSE
  \RETURN needs-review (conservatively not anyone-can-spend)
\ENDIF
\end{algorithmic}
\caption{Two-phase leaf classifier: guard detection, then provable-spendability
tiering. Push data is skipped so a checksig \emph{byte} embedded in an
inscription is never mistaken for an executed gate.}
\label{alg:classify}
\end{figure}

\paragraph*{Classifier validity and error direction}
Guard detection is a static filter, not a safety proof, and we state its bias
explicitly. (i)~It skips push data, so a checksig \emph{byte} inside an
inscription envelope is never counted as an executed gate (the byte re-audit of
\S\ref{sub:census} confirms $35{,}505$ templates carry a checksig byte but
\emph{zero} execute one). (ii)~It marks a leaf gated whenever a checksig-family
opcode appears in the executable stream, \emph{even inside a branch a spender
need not take}, so such a leaf is conservatively dropped from the gateless set and
our counts are a \emph{lower bound}, never an over-count. (iii)~Opcodes we do not
model route to \emph{needs-review} and are not counted as anyone-can-spend.
Positive labels, by contrast, are \emph{verified}: the provable tier evaluates
true from an empty stack, and \S\ref{sub:constructive} shows consensus accepts
representative gateless leaves spent with zero signatures. Residual error thus
biases the measured surface \emph{downward}.

\subsection{Vin-level attribution}\label{sub:vin}
We attribute exposure to the prevout lineage of the \emph{specific input that
triggers the reveal}, not to every co-input. Co-inputs are often fee sponsors or
key-path consolidations that were never exposed. We also recover every reveal in
a transaction, not only the first. This raised the distinct-address count from
$475{,}342$ to $578{,}197$ and the template count from $63{,}217$ to
$73{,}326$.
A canonical
false positive is \texttt{62e9300f\dots2e0f245}: a key-path \emph{sponsor} input
retained a balance while the actual reveal input's lineage held none;
transaction-level attribution would log a spurious live exposure, whereas
vin-level attribution classifies it as a historical reveal with no residual. At
census scale this correction is what keeps the standing-exposure count at three
rather than an inflated figure.

\subsection{Results}\label{sub:census}
\begin{table}[t]
\caption{Census funnel, mainnet blocks 709{,}635--940{,}065 (node-verified).}
\label{tab:funnel}\centering\footnotesize
\begin{tabular}{@{}lr@{}}
\toprule
\textbf{Stage} & \textbf{Count}\\ \midrule
Total Taproot script-path spends & 119{,}583{,}092\\
$\rightarrow$ non-signature-gated reveals (vin-resolved) & 2{,}174{,}656\\
$\rightarrow$ distinct gateless addresses & 578{,}197\\
$\rightarrow$ distinct templates & 73{,}326\\
$\rightarrow$ anyone-can-spend addresses & 578{,}139~(99.99\%)\\
$\rightarrow$ still holding balance & 3~(4{,}761 sat)\\
\bottomrule
\end{tabular}
\end{table}

\begin{table}[t]
\caption{Provable-spendability tiering (73{,}326 templates; 578{,}197 addresses).}
\label{tab:tiers}\centering\footnotesize
\begin{tabular}{@{}lrrr@{}}
\toprule
\textbf{Tier} & \textbf{Templates} & \textbf{Reveals} & \textbf{Addresses}\\ \midrule
anyone-can-spend (provable) & 4{,}437 & 960{,}801 & 487{,}486\\
acs (spender-supplied)      & 68{,}831 & 1{,}209{,}518 & 90{,}653\\
conditional hashlock        & 51 & 4{,}325 & 51\\
conditional timelock        & 1 & 4 & 1\\
\texttt{OP\_SUCCESSx}       & 2 & 3 & 2\\
needs-review                & 4 & 5 & 4\\ \midrule
\textbf{Total}              & \textbf{73{,}326} & \textbf{2{,}174{,}656} & \textbf{578{,}197}\\
\bottomrule
\end{tabular}
\end{table}

A byte re-audit found 35{,}505 templates with a checksig \emph{byte}, all inside
push data and \emph{zero} as an executed opcode. The network has already
accepted $>$2M zero-signature script-path spends.

\finding{Within the non-signature-gated reveals, anyone-can-spend is the norm:
578{,}139 of 578{,}197 addresses (99.99\%); only 52 are genuinely conditional.}

\finding{Yet the standing exposure is essentially closed: only 3 addresses
still hold funds (4{,}761 sat of dust), two accidental inscription carriers and
one deliberate, relay-sealed \texttt{OP\_SUCCESS126} experiment.}

Table~\ref{tab:liveexpo} lists all three with the economics that explain why even
these survive. Re-revealing a multi-kilobyte data-carrier tapscript costs far
more than the dust it guards. Only the 38-byte \texttt{OP\_SUCCESS126} leaf---a
deliberate ``What if we already have \texttt{OP\_CAT}?'' experiment---is
positive-EV, and that one is non-standard to relay. Inside the
MEV tier of \S\ref{sub:spectrum}, then, the economically recoverable standing
exposure is \emph{zero}: the two relayable UTXOs are negative-EV, and the only
positive-EV UTXO (about \$2) is reachable out of band alone.

\begin{table}[t]
\caption{Full standing exposure (node-verified balance census): three dust UTXOs,
with sweep economics at ${\approx}1.1$ sat/vB. Re-revealing a data-carrier leaf
costs more than the dust it guards.}
\label{tab:liveexpo}\centering\footnotesize
\begin{tabular}{@{}lrlrr@{}}
\toprule
\textbf{Address} & \textbf{Bal.} & \textbf{Leaf} & \textbf{Fee} & \textbf{Net}\\ \midrule
\texttt{bc1p8nlum9\dots} & 3{,}296 & \texttt{OP\_SUCCESS126} & 113 & $+3{,}183$\\
\texttt{bc1p7xf8uu\dots} & 799 & 44\,KB env. & 12{,}392 & $-11{,}593$\\
\texttt{bc1pps54j2\dots} & 666 & 48\,KB PNG & 13{,}654 & $-12{,}988$\\
\bottomrule
\end{tabular}
\end{table}

\paragraph*{Throughput vs.\ exposure}
It would be wrong to read this as ``these addresses only ever touched dust.''
Summed over the era, ${\approx}152$\,BTC (median 2{,}915 sat per reveal;
${\approx}19\%$ of reveals ${\ge}10{,}000$ sat) \emph{flowed through} the gateless
leaves. That is value the owners themselves moved by spending their own script
paths (owner-authorized throughput), not value left exposed to a third party.
Exposure is the \emph{residual balance a revealed gateless address still holds},
which anyone could now sweep. That is what the census measures, and it is three
dust UTXOs.

\subsection{Constructive validation}\label{sub:constructive}
On regtest we built genuine Taproot outputs committing representative gateless
leaves and spent them with \emph{zero signatures}: \texttt{OP\_TRUE} and two
spender-supplied envelopes were accepted and mined; \texttt{OP\_SUCCESS80} was
relay-rejected but consensus-valid via direct inclusion. Static classification
matches consensus behavior (Table~\ref{tab:construct}); together with the
${>}$2M already-confirmed zero-signature spends, this ties the criterion to
consensus, not merely to static analysis.

\begin{table}[t]
\caption{Constructive zero-signature spends on regtest: consensus accepts them.
The relay-rejected leaf is non-standard to relay yet consensus-valid via direct
block inclusion.}
\label{tab:construct}\centering\footnotesize
\begin{tabularx}{\columnwidth}{@{}Yccl@{}}
\toprule
\textbf{Leaf} & \textbf{Items} & \textbf{Sigs} & \textbf{Outcome}\\ \midrule
\texttt{OP\_TRUE} & 0 & 0 & mined\\
\texttt{OP\_FALSE OP\_IF\dots} & 1 & 0 & mined\\
push-A push-A \texttt{OP\_EQUALVERIFY} & 1 & 0 & mined\\
\texttt{OP\_SUCCESS80} & --- & 0 & relay-rejected\\
\bottomrule
\end{tabularx}
\end{table}

\subsection{Ordinals coupling}\label{sub:ordinals}
Roughly 99\% of the non-signature-gated events carry Ordinals
inscription-envelope markers: the protocol uses script-path spends to embed data,
so the gateless population is largely an inscription artifact, not a set of
deliberately weak locks. One clarification matters for reading that number: the
canonical \texttt{ord} envelope commits a \texttt{CHECKSIG} ahead of its
payload, and our guard detector labels it signature-gated, as it should. The
gateless population therefore consists of \emph{non-canonical} envelope variants
emitted by downstream tooling, so what the census tracks is a construction habit
in inscription tool chains rather than the inscription idea itself. This coupling
is architectural; it does not remove the security concern. The distinction
between \emph{protocol semantics} (what the inscription encodes) and
\emph{authorization semantics} (what gates the spend) is essential: an
inscription carrier that lacks a signature gate is no better authorized for
being an inscription. Crucially, the coupling is also what renders
the exposed set economically inert: the large embedded payload that makes a leaf
gateless is the same payload whose re-reveal cost exceeds the dust it guards
(\S\ref{sub:census}). We therefore treat Ordinals coupling as a structural
variable to control for, not as a mitigation. Table~\ref{tab:families} makes
this concrete: the five largest families---all inscription/envelope
machinery---carry ${\approx}144$ of the ${\approx}152$\,BTC that ever flowed
through gateless leaves, whereas the only genuinely reuse-exploitable hashlock
family (the bws6 target of \S\ref{sec:demo}) accounts for $0.08$\,BTC.

\begin{table}[t]
\caption{Largest gateless-leaf families by throughput, grouped by script
skeleton (73{,}326 templates, blocks 709{,}635--940{,}065). The surface is
dominated by inscription/envelope machinery; the reuse-exploitable hashlock
class is negligible.}
\label{tab:families}\centering\footnotesize
\begin{tabularx}{\columnwidth}{@{}Ylrr@{}}
\toprule
\textbf{Family (script skeleton)} & \textbf{Tier} & \textbf{BTC} & \textbf{Reveals}\\ \midrule
dummy \texttt{<a> <a> EQUALVERIFY} $+$ env. & acs-s & 96.7 & 849{,}056\\
env. $+$ trailing \texttt{OP\_TRUE}       & acs   & 29.1 & 957{,}934\\
drop item $+$ env. $+$ \texttt{OP\_TRUE}  & acs-s & 11.6 & 259{,}820\\
pure env.\ (most numerous, 31k tpl)       & acs-s & 3.5  & 61{,}432\\
\texttt{OP\_1 VERIFY} dummy $+$ env.       & acs-s & 3.0  & 36{,}246\\ \midrule
\texttt{HASH160} hashlock $+$ env.\ (bws6-class) & hashlock & 0.08 & 4{,}307\\
bare \texttt{OP\_TRUE}                     & acs   & 0.05 & 107\\
\bottomrule
\end{tabularx}
\end{table}

\subsection{Survivorship bias}\label{sub:sieve}
A \texttt{scantxoutset} balance census cannot distinguish ``value never flowed
through a weak leaf'' from ``value flowed through and was already swept'': a
successful theft \emph{removes} the UTXO. The three outputs stolen from us in
\S\ref{sec:demo} read as balance $=0$ today---not because they were never
exposed, but because they were swept.

\finding{A near-empty census cannot be read as safety: an empty balance snapshot
is equally the expected signature of a sweeper that already removed everything
worth removing (\S\ref{sub:replication} bounds how reliably it does so).}

\section{Dynamic Security Model}\label{sec:model}
\subsection{Reveal-history security}\label{sub:regimes}
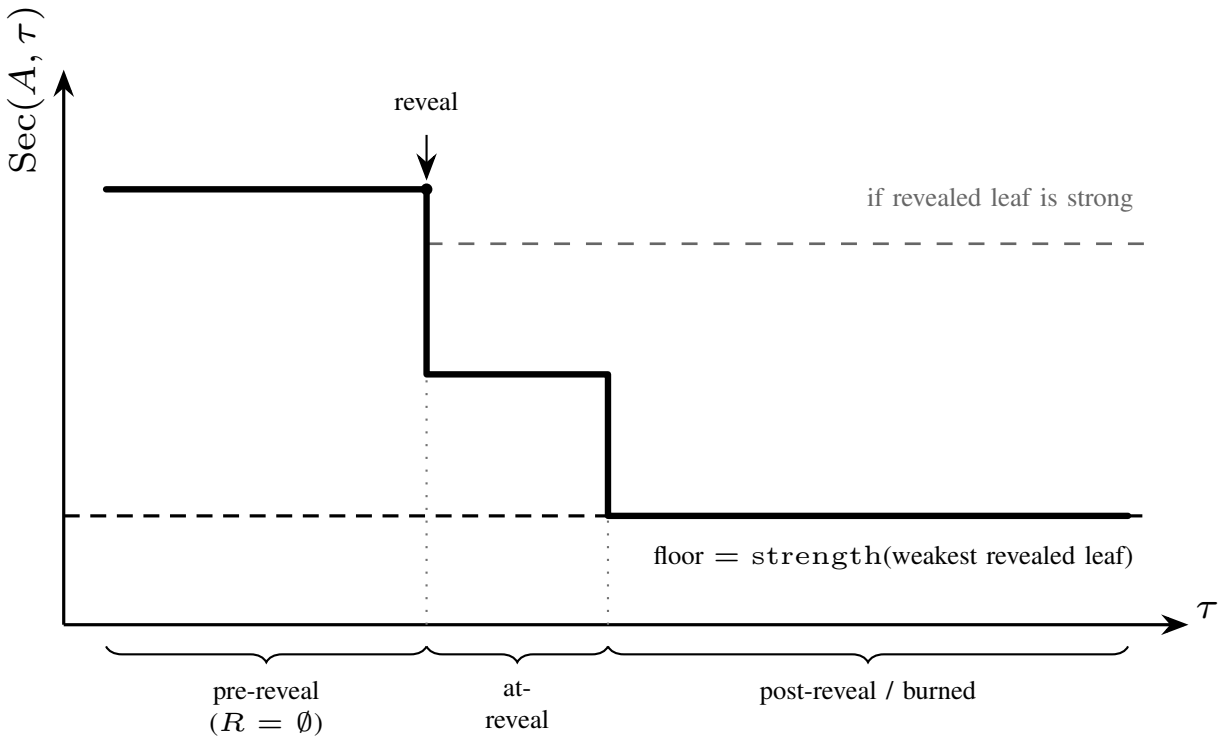
\begin{figure}[t]\centering
\begin{tikzpicture}[
  x=8mm,y=7.2mm,
  font=\scriptsize,
  >={Stealth[length=1.8mm]},
]
\draw[->,line width=0.6pt] (0,0) -- (9.3,0)
      node[anchor=south west,inner sep=1pt]{\scriptsize $\tau$};
\draw[->,line width=0.6pt] (0,0) -- (0,5.1)
      node[above=-0.4mm,anchor=south east,rotate=90,xshift=6mm]
      {\scriptsize $\mathrm{Sec}(A,\tau)$};

\draw[dotted,black!55] (3,0) -- (3,4);
\draw[dotted,black!55] (4.5,0) -- (4.5,2.3);

\draw[dashed,line width=0.5pt,black!60] (3,3.5) -- (9.0,3.5);
\node[anchor=east,black!60,font=\tiny] at (9.0,3.9)
  {if revealed leaf is strong};

\draw[densely dashed,line width=0.6pt] (0,1) -- (9.0,1);
\node[anchor=east,font=\tiny] at (9.0,0.62)
  {floor $=\mathrm{strength}$(weakest revealed leaf)};

\draw[line width=1.2pt,line cap=round,line join=round]
  (0.35,4) -- (3,4)          
        -- (3,2.3) -- (4.5,2.3)  
        -- (4.5,1) -- (8.8,1);   

\fill (3,4) circle (1.1pt);
\node[anchor=south,font=\tiny] at (3,4.55) {reveal};
\draw[->,line width=0.4pt] (3,4.5) -- (3,4.08);

\draw[decorate,decoration={brace,amplitude=3pt,mirror,raise=1pt}]
  (0.35,-0.15) -- (3,-0.15)
  node[midway,below=4pt,font=\tiny,align=center]{pre-reveal\\($R=\emptyset$)};
\draw[decorate,decoration={brace,amplitude=3pt,mirror,raise=1pt}]
  (3,-0.15) -- (4.5,-0.15)
  node[midway,below=4pt,font=\tiny,align=center]{at-\\reveal};
\draw[decorate,decoration={brace,amplitude=3pt,mirror,raise=1pt}]
  (4.5,-0.15) -- (8.8,-0.15)
  node[midway,below=4pt,font=\tiny,align=center]{post-reveal / burned};
\end{tikzpicture}
\caption{Reveal-history-dependent security $\mathrm{Sec}(A,\tau)$: flat and
strong while no leaf is revealed ($R=\emptyset$), a transient step down at the
reveal (the witness enters the mempool and the revealing spend is
front-runnable), then a permanent floor at the strength of the weakest revealed
leaf once the address is burned. The dashed line shows the contrast when every
revealed leaf is strong.}
\label{fig:regimes}
\end{figure}

Let $A$ commit leaves $L_1,\dots,L_n$ under $P$, and $R(A,\tau)$ the leaves
revealed by time $\tau$. Define
\begin{equation}\label{eq:sec}
\mathrm{Sec}(A,\tau)=\min_{L_i\in R(A,\tau)}\mathrm{strength}(L_i),
\end{equation}
with $\mathrm{Sec}=\mathrm{strength}(\text{key-path})$ while $R=\emptyset$.
$\mathrm{Sec}$ is non-increasing in $\tau$ and passes through three regimes
(Fig.~\ref{fig:regimes}):
\begin{itemize}
  \item \textbf{pre-reveal} ($R=\emptyset$): strong; all leaves hidden in the
  commitment.
  \item \textbf{at-reveal}: the revealing transaction is itself exploitable---its
  witness exposes the leaf in the mempool, enabling a front-run of that very
  spend (Mode~A, \S\ref{sub:witness}).
  \item \textbf{post-reveal / burned}: if any revealed leaf is weak, $A$ is
  permanently compromised; every current and future deposit is spendable by
  anyone via that leaf (Mode~B).
\end{itemize}

\begin{observation}[Leaf-inheritance]\label{obs:inherit}
For a leaf $L_i$ revealed at $\tau$ and any UTXO $u$ at $A$ unspent at
$\tau'\ge\tau$, anyone who can satisfy $L_i$ can spend $u$ by reusing
$(\textit{tapscript}_i,\textit{control\_block}_i)$ and changing only the
outpoint. If $L_i$ needs no secret, every present/future UTXO at $A$ is
spendable by anyone.
\end{observation}

\noindent\emph{Corollary (defensive richness backfires).} Adding leaves or a
timelock---normally read as extra safety---can \emph{lower} $\mathrm{Sec}$ once a
weak leaf is present. Each committed leaf is one more chance for a weak one, and
a timelock merely widens the window during which the weak leaf governs the funds
(\S\ref{sub:paradox}).

\subsection{Owner-unspendability}\label{sub:prop}
Take a burned UTXO $u$ of value $v$ whose weak leaf is anyone-can-spend; both the
owner (to recover $v$) and an adversary (to capture $v$) can broadcast
conflicting spends. Willingness-to-pay does not separate them: an owner facing
total loss prefers $v-f$ to $0$ and so will also bid up to $v-\varepsilon$. The
asymmetry that favors the adversary is \textbf{timing} and \textbf{inventory}:
\begin{itemize}
  \item \emph{Second-mover advantage.} The adversary acts \emph{second}: it sees
  the owner's reveal in the public mempool and need only outbid by a small
  increment $+\delta$. The owner, moving first, cannot pre-empt a bid that does
  not yet exist; in a replacement race the last replacer wins.
  \item \emph{Inventory.} A pre-positioned sweeper holds a ladder of right-sized
  pad UTXOs (\S\ref{sub:anatomy}), assembling a conflict with less wasted change
  and a lower \emph{marginal} fee for the same effective bid.
\end{itemize}
\begin{proposition}[Owner-unspendability]\label{prop:owner}
Assume public-mempool submission with (opt-in or full) RBF replacement and a
rational profit-maximizing adversary that observes the mempool. Then for $v$
above the value floor (\S\ref{sub:floor}) the owner generally cannot win the fee
auction for $u$: the second-moving, inventory-equipped adversary can
match-and-outbid any owner bid, so a public-preimage / anyone-can-spend leaf
renders its outputs \emph{practically} unspendable by their owner via the public
mempool.
\end{proposition}
This is an economic argument under the stated assumptions, \emph{not} a
cryptographic proof. Leaving the public mempool does not rescue the owner
either, because the same channel is open to the adversary; we make this precise
below.

\smallskip\noindent\textbf{A game-theoretic formalization.} We now upgrade the
economic argument to the strict statement (Theorem~\ref{thm:owner}) that
specializes Proposition~\ref{prop:owner}.

\emph{Players and payoffs.} A single burned UTXO $u$ at address $A$ has value
$v>0$ and a revealed anyone-can-spend leaf $L$, so by
Observation~\ref{obs:inherit} any party can build a valid spend of $u$. The
owner $O$ and the adversary $B$ are risk-neutral profit-maximizers. Whoever
confirms a spend of $u$ redirects the output to an address it controls. A player
$i\in\{O,B\}$ that confirms a spend paying miner fee $f$ obtains net payoff
$v-f-c_i$, where $c_i\ge0$ is its marginal construction cost: extra inputs,
wasted change, and, for $B$, the amortized upkeep of the pad ladder of
\S\ref{sub:anatomy}. A player that confirms nothing gets $0$; if that player is
the owner, $B$ captures its stake. Fees lie on a satoshi grid, and a valid
replacement must raise the absolute fee by at least $\delta(L)>0$, the
incremental-relay charge for the replacement's \emph{own} size \cite{bip125}, so
$\delta$ scales with the revealed witness just as $f_{\min}(L)$ does.

\emph{Timing and information.} The interaction is a finite sequence of
replacement rounds ending at the next block $T$. The mempool is public (perfect
monitoring): before each round both players observe the current highest-fee
conflicting spend of $u$. Under full-RBF a higher-fee conflict evicts a
lower-fee one, and since a fee-maximizing miner includes the highest-fee
conflict it sees, the last player to post a surviving conflict before $T$ wins
$u$ (the \emph{last-replacer} rule). The owner must broadcast first---the reveal
is itself the transaction that discloses $L$ (\S\ref{sub:witness})---and $B$
conditions each bid on the observed history whereas $O$ cannot condition on a bid
not yet posted; hence $B$ is structurally the last mover. We assume: (A1) both
players are rational and maximize expected net payoff; (A2) $B$ observes the
mempool and can post a conflict in every round, including the one immediately
before $T$; (A3) an \emph{inventory advantage} $c_B\le c_O$; and (A4) $v$ exceeds
the participation floor $f_{\min}(L)+c_B$ of \S\ref{sub:floor}. Write the
reservation fees---the largest fee each will pay rather than lose---as
$\bar f_B=v-c_B$ and $\bar f_O=v-c_O-r$, where $r\ge0$ is the least net recovery
for which $O$ bothers to contest; by (A3), $\bar f_B-\bar f_O=(c_O-c_B)+r\ge0$.

\begin{theorem}[Owner-unspendability, strict form]\label{thm:owner}
Under \textup{(A1)--(A4)} the replacement game has a subgame-perfect equilibrium,
and in every subgame-perfect equilibrium whose winner earns a nonnegative payoff
the adversary confirms a spend of $u$ whenever
\begin{equation}\label{eq:winclause}
(c_O-c_B)+r\;\ge\;\delta,
\end{equation}
i.e.\ whenever the owner's cost handicap plus its required surplus is at least
one relay increment. The winning fee is $f^\star=\bar f_O+\delta=v-c_O-r+\delta$
and the adversary's realized margin is
\[
\varepsilon\;=\;v-f^\star-c_B\;=\;(c_O-c_B)+r-\delta\;\ge\;0 .
\]
The owner recovers nothing; it prevails only in the degenerate case
$(c_O-c_B)+r<\delta$ (no cost handicap and recovery valued at essentially one
increment, $r\to0$, $c_O\to c_B$).
\end{theorem}

\begin{proof}
Solve by backward induction under the last-replacer rule. At any round let $f$
be a standing best conflicting fee posted by $O$. Since $B$ moves after $O$
(A2), overbidding to $f+\delta$ yields $B$ the payoff $v-(f+\delta)-c_B=
\bar f_B-(f+\delta)$ if it wins and $0$ if it concedes, so $B$ overbids iff
$f+\delta\le\bar f_B$, i.e.\ $f\le\bar f_B-\delta$. Any fee $O$ can afford
satisfies $f\le\bar f_O$, and under \eqref{eq:winclause}
$\bar f_O\le\bar f_B-\delta$; hence $B$ overbids every affordable owner fee.
An owner re-raise is futile because (A2) grants $B$ a further round after it.
The cheapest win for $B$ lets $O$ post its reservation $\bar f_O$ and replies
with $f^\star=\bar f_O+\delta\le\bar f_B$, giving margin
$\varepsilon=\bar f_B-f^\star=(c_O-c_B)+r-\delta\ge0$; a smaller reply invites an
owner re-raise and a larger one is dominated. The owner's payoff is $0$: it
cannot bid above $\bar f_O$ without a negative payoff (worse than conceding),
and any bid at most $\bar f_O$ is overbid. If instead \eqref{eq:winclause}
fails, $O$ can post $f_O$ with $\bar f_B-\delta<f_O\le\bar f_O$, which $B$ cannot
profitably overbid ($f_O+\delta>\bar f_B$), and $O$ wins. Finiteness of the grid
and of the horizon $T$ gives existence.
\end{proof}

Both sides of \eqref{eq:winclause} are measurable, and neither is a universal
constant. At the default incremental relay rate of $1$\,sat/vB, $\delta(L)$ is
tens of satoshis for a compact leaf such as our 38-byte hashlock but
${\approx}11{,}000$\,sat for a 44\,KB data-carrier leaf, whereas the inventory
gap $c_O-c_B$ is at most a few hundred satoshis. The theorem therefore applies
to \emph{compact} weak leaves---the deliberately weak locks of
\S\ref{sec:demo}---and not to the data-carrier population that dominates
\S\ref{sec:measure}. Owners in that population are shielded by the same
re-reveal cost that also deters sweeping (Table~\ref{tab:liveexpo}). Where the
theorem does apply, the margin
$\varepsilon=(c_O-c_B)+r-\delta$ is the ${\approx}90$-sat net we measure
(\S\ref{sub:anatomy}).

\begin{corollary}[Competitive limit]\label{cor:compete}
With $m\ge2$ adversaries of common reservation $\bar f_B=v-c_B$, the
public-mempool race among them is an ascending, Bertrand-type auction: the
winning fee rises to $\bar f_B$, so $\varepsilon\to0$ and the miner captures the
surplus. A latency-racing priority-gas variant \cite{daian20} adds an all-pay
component from wasted broadcasts. The ${\approx}90$-sat margin of \S\ref{sub:anatomy} is thus an
artifact of the observed monopoly, and the effective value floor of
\S\ref{sub:floor} \emph{rises} under competition.
\end{corollary}
\noindent We have seen this limit resolve live, though outside Taproot: on a
legacy anyone-can-spend P2SH honeypot of ours, one bot's capture was replaced by
a second that paid the whole $2{,}000$-sat prize to fees (\texttt{313a5be2},
block 955{,}730)---winner nothing, miner everything.

\emph{Symmetry of the out-of-band escape.} Submitting $u$'s spend straight to a
miner removes $B$'s monitoring advantage (A2) and turns the race into a
sealed-bid tender. But the reservation ranking $\bar f_B\ge\bar f_O$ (A3) is
unchanged and the same channel is open to $B$, so out-of-band submission breaks
the public-mempool game rather than rescuing the owner.

\subsection{Value floor as a sieve}\label{sub:floor}
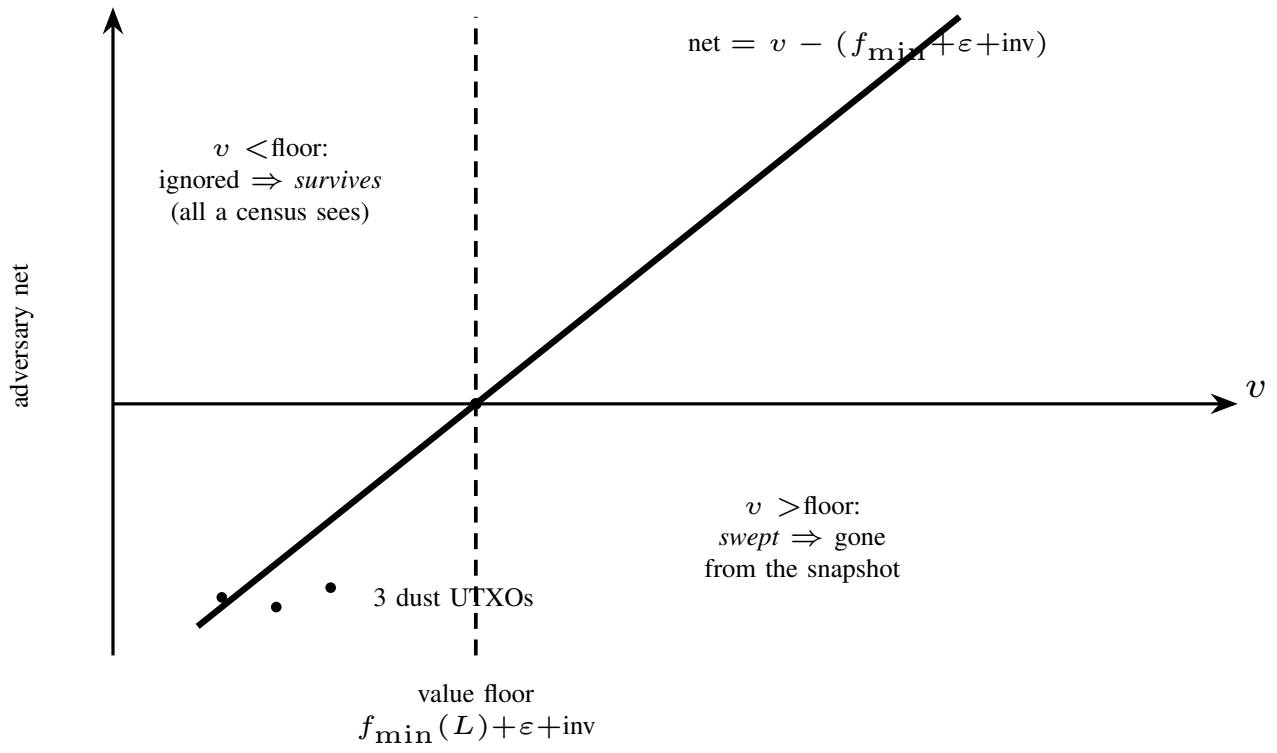
\begin{figure}[t]\centering
\begin{tikzpicture}[x=8mm,y=6.4mm,font=\scriptsize,>={Stealth[length=1.8mm]}]
\draw[->,line width=0.6pt] (0,0) -- (9.3,0)
  node[anchor=south west,inner sep=1pt]{$v$};
\draw[->,line width=0.6pt] (0,-2.6) -- (0,4.1);
\node[rotate=90,font=\tiny,anchor=south] at (-0.5,0.7) {adversary net};
\draw[line width=1.2pt] (0.7,-2.3) -- (7.0,4.0);
\node[anchor=west,font=\tiny] at (4.6,3.7)
  {net $=v-(f_{\min}{+}\varepsilon{+}\text{inv})$};
\draw[densely dashed,line width=0.7pt] (3,-2.6) -- (3,4.0);
\node[anchor=north,font=\tiny,align=center] at (3,-2.7)
  {value floor\\$f_{\min}(L){+}\varepsilon{+}$inv};
\fill (3,0) circle (1.1pt);
\node[align=center,font=\tiny] at (1.3,2.3)
  {$v<$floor:\\ignored $\Rightarrow$ \emph{survives}\\(all a census sees)};
\node[align=center,font=\tiny] at (5.7,-1.4)
  {$v>$floor:\\\emph{swept} $\Rightarrow$ gone\\from the snapshot};
\fill (0.9,-2.0) circle (1pt); \fill (1.35,-2.1) circle (1pt);
\fill (1.8,-1.9) circle (1pt);
\node[anchor=west,font=\tiny] at (2.0,-2.0) {3 dust UTXOs};
\end{tikzpicture}
\caption{The value floor as a sieve. An adversary sweeps $u$ only where its net
$v-(f_{\min}(L){+}\varepsilon{+}\text{inventory})>0$ (right of the floor), and
that value is then removed from the live UTXO set, so a present-day balance
census never sees it; only sub-floor dust survives. Because $f_{\min}(L)$ scales
with witness size, a multi-kilobyte data-carrier leaf pushes the floor far
right, leaving almost all of its value below-floor and inert.}
\label{fig:sieve}
\end{figure}

A single ``fee'' hides three different costs, and we keep them apart. The
\emph{fee floor} $f_{\min}(L)$ is the minimum confirmable fee; it scales with
witness size, and for a data-carrier leaf it is dominated by re-revealing the
multi-kilobyte tapscript rather than by $v$. The \emph{margin} $\varepsilon$ is
a satoshi quantity, not a rate. The \emph{inventory} cost is the amortized
upkeep of the pad ladder.
\begin{corollary}[Value floor]\label{cor:floor}
Sweeping is profitable only when $v > f_{\min}(L)+\varepsilon+\text{inventory}$,
where $f_{\min}(L)$ scales with witness size. Below the floor the adversary
ignores $u$ (Fig.~\ref{fig:sieve}).
\end{corollary}
\finding{The value floor acts as a sieve. Value above it is swept and removed
from the live set, so a present-day census never sees it; value below it
survives as dust. That is why \S\ref{sec:measure}'s census reads near-empty.}
\textbf{Single-sweeper caveat:} these population economics are monopoly-regime
(Corollary~\ref{cor:compete}).

\section{Mainnet Demonstration}\label{sec:demo}
An \textbf{existence proof, not a prevalence estimate}: one adversary, one day,
three of eight outputs, all of them our own funds (ethics in
\S\ref{sub:ethics}).

\subsection{Setup}\label{sub:setup}
We built two honeypot addresses with \texttt{bitcoinutils} from freshly generated
keys. The
\textbf{four-leaf} address (\texttt{\footnotesize bc1psd36\dots vdz4u}) commits a
hashlock on \texttt{"helloworld"}, a 2-of-2 \texttt{OP\_CHECKSIGADD}, a CSV
timelock \cite{bip68} with a signature, and a P2PK leaf, plus the key path. The
\textbf{two-leaf} address commits the same hashlock and a P2PK leaf. Before any
mainnet spend we rehearsed all five spending paths of the four-leaf design on
regtest---its four leaves plus the key path---and all five confirmed. Each path
was funded with
a distinct, identifiable amount and then spent back to a single recovery
address, so every spend is attributable on-chain. The hashlock leaf is the
deliberately weak one. We repeated the identical
constructions on signet as a control (\S\ref{sub:signet}) and moved only our own
funds throughout (\S\ref{sub:ethics}).

\subsection{Transaction record}\label{sub:record}
\begin{table}[t]
\caption{Eight mainnet spends. Every signature-protected path returned to us;
every hashlock-reachable output was taken; all thefts $\rightarrow$ one address.}
\label{tab:eight}\centering\footnotesize
\begin{tabular}{@{}llll@{}}
\toprule
\textbf{Path} & \textbf{sat} & \textbf{Our spend} & \textbf{Outcome}\\ \midrule
4-leaf key path   & 2000 & \texttt{99e12bdb} & $\rightarrow$ owner\\
4-leaf hashlock   & 1900 & \texttt{44bb8526}\,(repl.) & \textbf{stolen} \texttt{9fc1923c}\\
4-leaf multisig   & 1800 & \texttt{afc009da} & $\rightarrow$ owner\\
4-leaf CSV        & 1700 & \texttt{29e4b277}\,(repl.) & \textbf{stolen} \texttt{4986e0ad}\\
4-leaf P2PK       & 1600 & \texttt{c172256d} & $\rightarrow$ owner\\
4-leaf multisig 2 & 1500 & \texttt{a4db7cf3} & $\rightarrow$ owner\\
2-leaf hashlock   & 1600 & \texttt{7b1b1e37}\,(repl.) & \textbf{stolen} \texttt{16c1b282}\\
2-leaf P2PK       & 1500 & \texttt{4404c344} & $\rightarrow$ owner\\
\bottomrule
\end{tabular}
\end{table}

\begin{table}[t]
\caption{Node-verified timeline of the four-leaf address (real feerates, sat/vB).}
\label{tab:timeline}\centering\footnotesize
\begin{tabular}{@{}llll@{}}
\toprule
\textbf{Blk} & \textbf{Event} & \textbf{Tx} & \textbf{Rate}\\ \midrule
954953 & owner key-path spend & \texttt{99e12bdb} & 2.53\\
954954 & five paths funded & --- & 1.00\\
954955 & \textbf{hashlock reveal front-run} (1900) & \texttt{9fc1923c} & \textbf{9.56}\\
954955 & three owner spends (same block) & 3 txs & 1.6--1.9\\
954956 & \textbf{Mode-B reuse} (CSV 1700) & \texttt{4986e0ad} & 3.81\\
\bottomrule
\end{tabular}
\end{table}

\finding{An autonomous bot took three of the eight exposed outputs within
minutes on mainnet---an existence proof that a \emph{reveal-aware} sweeper
already operates. Whether it generalizes past dictionary-known preimages is
untested (\S\ref{sub:threats}).}

\subsection{Witness evidence and modes}\label{sub:witness}
The CSV-theft witness \texttt{4986e0ad} contains, verbatim, the three items our
hashlock spend first published (decoded below): the preimage, the leaf-0
tapscript, and the leaf-0 control block---direct, independently verifiable
on-chain proof of \textbf{capability reuse}.

\begin{center}\fbox{\parbox{0.92\columnwidth}{\ttfamily\scriptsize
w[0] = 68656c6c6f776f726c64\hfill(preimage "helloworld")\\
w[1] = a820\,936a185c..07af\,8851\\
\hspace*{1.2em}(tapscript = OP\_SHA256 <h> OP\_EQUALVERIFY OP\_TRUE)\\
w[2] = c0\,<32B P>\,<merkle path>\hfill(control block, leaf 0)\\
nSequence = 0xffffffff\hfill(input field, not a witness item)
}}\end{center}

\noindent Because \texttt{w[1]} carries no signature and \texttt{w[2]} is
identical for every output of the address, the adversary reproduced this exact
stack against a UTXO we intended for the CSV path, changing only the outpoint.
This is \textbf{Mode B} (spending an unspent UTXO at a burned address, where RBF
plays no role), distinct from \textbf{Mode A} (replacing a pending reveal). Our
2-leaf reveal was \emph{non-RBF} yet was replaced anyway, because full-RBF relay
has made the opt-in signal moot \cite{corefullrbf}.

\finding{The adversary's bid tracks contention, not value: the contested
front-run paid 9.56 sat/vB ($\approx$95\% of the capture) while the uncontested
Mode-B sweep needed only 3.81 sat/vB.}

\subsection{Signet control}\label{sub:signet}
Identical code on signet spent all paths cleanly (hashlock \texttt{35d14e2f}),
isolating a profit-motivated mainnet adversary, not a construction defect.
\textbf{Caveats:} the control changes two variables (network \emph{and} profit
motive) and cannot rule out a known-preimage dictionary scanner---our only
preimage was the dictionary word \texttt{"helloworld"} (\S\ref{sub:threats}).

\subsection{Replication: an intermittent adversary}\label{sub:replication}
Five days later we re-funded the \emph{same}, already-burned four-leaf address
with 1{,}600 sat and re-revealed leaf~0 at 8.98 sat/vB. No conflicting spend
appeared and we recovered the output ourselves (\texttt{67ce91bc}, block
955{,}702): the adversary did not act on a target it had swept twice, at a value
it had taken before. One trial cannot separate a monitor that stopped watching
this address, a wake threshold raised for an already-harvested target, and a
timing artifact (our reveal slipped ${\approx}47$ min past plan). We report it
because it bounds the model rather than the mechanism. Reveal-driven exposure is
a \emph{standing capability}, but its exercise is intermittent.
Assumption~(A2)---an adversary present in every replacement round---is therefore
an upper bound on adversary presence, and the sieve of \S\ref{sub:floor} is a
mechanism we can demonstrate rather than a rate we can estimate.

\subsection{What the chain proves}\label{sub:proves}
The confirmed chain proves \textbf{capability reuse} outright: all three thefts
present the same preimage, tapscript, and control block, paying one address. It
cannot alone prove the stronger \textbf{front-running} claim, because it records
\emph{which} transaction confirmed, not the mempool race that preceded it.
Because we originated the reveals, we hold four of the five things such a claim
wants:
broadcast order (ours first), a same-input conflict by construction, on-chain
replacement fees (the winning \texttt{9fc1923c} paid 9.56 sat/vB against our
${\sim}$1.6--2.5), and node-verified block placement (our reveal absent from the
chain, the conflict in block 954{,}955). We lack only first-seen timestamps from
an independent mempool vantage point, and those cannot be recovered after the
fact. We therefore rest the load-bearing claim on reuse. The rigorous complement
is an instrumented reveal/replace race watched from several relay vantage
points.

\subsection{Adversary anatomy}\label{sub:anatomy}
By its behavior the adversary \texttt{\footnotesize bc1pws6\dots hns5c} is a
persistent, funded, autonomous MEV searcher---a broad harvester rather than a
targeted attacker, though an intermittently active one
(\S\ref{sub:replication}). At block 955{,}245 it held 272 UTXOs worth only
${\approx}0.22$\,BTC (node-verified via \texttt{scantxoutset}). Since mid-2024,
${\approx}270$\,BTC of \emph{lifetime throughput} has passed through it across
${\approx}14{,}700$ transactions. That is throughput, \textbf{not} profit: most
of it is the pad ladder's working-capital churn, and after two years of
operation the standing balance is still ${\approx}0.22$\,BTC. Its inferred pipeline has four
stages: ingest the public mempool; inspect each
input's witness for exploitable structure (a revealed anyone-can-spend tapscript,
or a hashlock whose preimage is in the spending witness); build a conflicting
transaction spending the same UTXO to itself; and confirm it (higher-fee RBF, or
a direct spend of an already-burned UTXO).

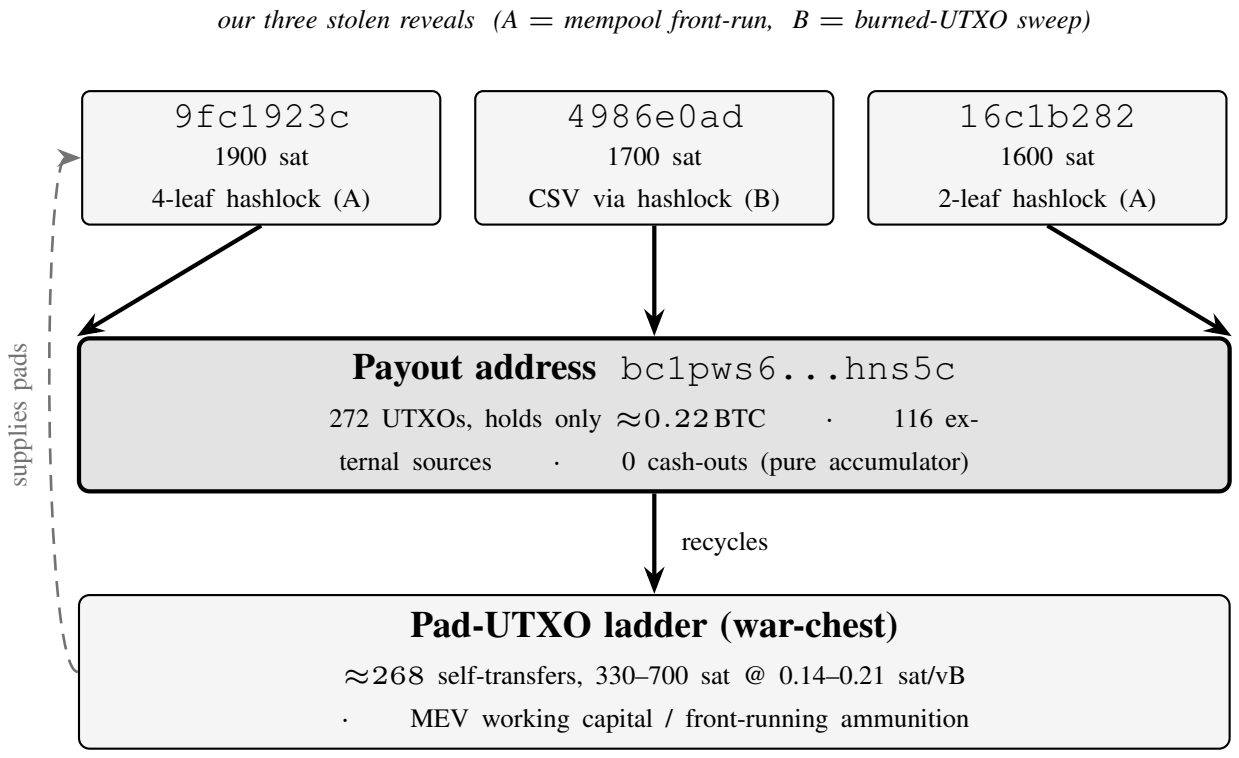
\begin{figure}[t]\centering
\begin{tikzpicture}[
  font=\scriptsize,
  >={Stealth[length=1.8mm]},
  prey/.style={draw,rounded corners=1.5pt,align=center,fill=black!4,
               inner sep=2.4pt,text width=22mm,line width=0.4pt},
  wide/.style={draw,rounded corners=2pt,align=center,
               inner sep=3pt,text width=74mm,line width=0.4pt},
  sink/.style={wide,fill=black!11,line width=0.8pt},
  pad/.style={wide,fill=black!4},
  arr/.style={-{Stealth[length=1.8mm]},line width=0.8pt},
  farr/.style={-{Stealth[length=1.6mm]},line width=0.5pt,densely dashed,black!55},
]
\node[font=\tiny\itshape] at (0,2.95)
  {our three stolen reveals \ (A $=$ mempool front-run, \ B $=$ burned-UTXO sweep)};
\node[prey] (p1) at (-2.6,2.05)
  {\texttt{9fc1923c}\\[1pt]{\tiny 1900 sat\\ 4-leaf hashlock (A)}};
\node[prey] (p2) at (0,2.05)
  {\texttt{4986e0ad}\\[1pt]{\tiny 1700 sat\\ CSV via hashlock (B)}};
\node[prey] (p3) at (2.6,2.05)
  {\texttt{16c1b282}\\[1pt]{\tiny 1600 sat\\ 2-leaf hashlock (A)}};

\node[sink] (s) at (0,0.35)
  {\textbf{Payout address}~~\texttt{\scriptsize bc1pws6\dots hns5c}\\[1pt]
   {\tiny 272 UTXOs, holds only ${\approx}0.22$\,BTC $\;\cdot\;$
    116 external sources $\;\cdot\;$ 0 cash-outs (pure accumulator)}};

\node[pad] (pad) at (0,-1.35)
  {\textbf{Pad-UTXO ladder (war-chest)}\\[1pt]
   {\tiny ${\approx}268$ self-transfers, 330--700 sat @ 0.14--0.21 sat/vB
    $\;\cdot\;$ MEV working capital / front-running ammunition}};

\draw[arr] (p1.south) -- (s.north west);
\draw[arr] (p2.south) -- (s.north);
\draw[arr] (p3.south) -- (s.north east);
\draw[arr] (s.south) -- (pad.north)
   node[midway,right=0.5mm,font=\tiny]{recycles};
\draw[farr] (pad.west) .. controls (-4.05,-1.35) and (-4.05,2.05) .. (p1.west)
   node[pos=0.5,font=\tiny,black!55,rotate=90,anchor=south]{supplies pads};
\end{tikzpicture}
\caption{Adversary fund flow (our attribution toolkit; chain-verified). Three
stolen reveals converge on one payout address, which recycles value through a
pad-UTXO ladder that in turn supplies the pads used to front-run. The
${\approx}270$\,BTC lifetime throughput is self-recycle, \emph{not}
profit---the net captured from our experiment was $1{,}385$ sat and the
address's standing balance is only ${\approx}0.22$\,BTC.}\label{fig:fundflow}
\end{figure}

Its fee behavior tracks contention. On the contested 2-leaf theft
(\texttt{16c1b282}) it combined a 1{,}225-sat pad with our 1{,}600-sat output,
paid out 1{,}315, and burned a \textbf{1{,}510-sat fee ($\approx$94\%)} for a
${\approx}$90-sat net. The four-leaf hashlock theft (\texttt{9fc1923c}) follows
the same pattern (Table~\ref{tab:calib}).
It maintains a ladder of hundreds of
${\sim}$330--700-sat self-transfers at 0.14--0.21 sat/vB as working
capital---MEV inventory management (Fig.~\ref{fig:fundflow}). Our data cannot
separate two objective functions---per-transaction profit maximization and
throughput/turnover---and we do not claim to settle which one the bot pursues.
The constants these behaviors calibrate (Table~\ref{tab:calib}) parameterize the
value floor of \S\ref{sub:floor} and our signet monitors.

\begin{table}[t]
\caption{Adversary constants calibrated from the 2026-06-22 mainnet captures.}
\label{tab:calib}\centering\footnotesize
\begin{tabular}{@{}lll@{}}
\toprule
\textbf{Constant} & \textbf{Value} & \textbf{Calibrated from}\\ \midrule
margin $\varepsilon$ & ${\approx}$90 sat & contested-capture net\\
monopoly feerate & 3.81 sat/vB & uncontested sweep \texttt{4986e0ad}\\
competitive feerate & 9.56 sat/vB & contested front-run \texttt{9fc1923c}\\
pad denomination & 610 / 330 sat & mainnet / signet dust floor\\
\bottomrule
\end{tabular}
\end{table}

\subsection{Timelock paradox}\label{sub:paradox}
The CSV output could not be spent by us until its 2-block timelock matured; that
wait left it exposed at an already-burned address and it was swept the next block.

\finding{Timelock paradox: a relative-timelock leaf co-committed with a weak
leaf is \emph{more} exposed than an immediately-spendable one---the security
feature widens the theft window.}

\section{Detection and Defense}\label{sec:defense}
Exposure is created at spend time and is fully public. A scanner can therefore
flag at-risk and burned addresses from chain data alone, with no secret and no
owner cooperation: it runs the classifier of Fig.~\ref{alg:classify} in reverse
over confirmed reveals and cross-checks the live UTXO set. The signals fall out
of \S\ref{sec:measure}--\ref{sec:demo}:
\begin{itemize}
  \item revealed anyone-can-spend / no-signature leaves (the address is burned);
  \item low-entropy or dictionary-known hashlock preimages (functionally
  anyone-can-spend);
  \item a sibling tapleaf-hash matching a \emph{known} weak-template
  dictionary---a dictionary match, not preimage recovery, so it warns
  \emph{before} that sibling is ever revealed;
  \item reused addresses still receiving after a weak reveal (each new deposit is
  a live target), cross-checked against the live UTXO set.
\end{itemize}

\finding{The same public reveal that arms the attacker arms the auditor: our
detector flags every burned address in \S\ref{sec:demo} from the published
witnesses alone---the attacker's classifier, run in reverse to warn before deposit.}

\paragraph*{Evaluation}
Run over the census and our own experiment, the detector recovers every known
exposure from public witnesses alone---all three standing-exposure addresses of
Table~\ref{tab:liveexpo} and both burned honeypot addresses---with no false
positive on any signature-gated path. Because it is the classifier an attacker
would run, its recall equals the attacker's. The asymmetry is \emph{timing}: the
auditor can flag an address \emph{before} a deposit, whereas the attacker must
wait for the reveal.

\paragraph*{Construction guidance}
Treat a public reveal as permanent, and design accordingly: never co-commit a
confidentiality-dependent or low-entropy leaf with paths you intend to keep;
never reuse a gateless address after its first reveal; and do not assume a
timelock protects co-committed funds (\S\ref{sub:paradox}).

\section{Discussion}\label{sec:discuss}
\subsection{Threats to validity}\label{sub:threats}
\begin{itemize}
  \item \textbf{Existence proof, not prevalence:} $n{=}1$ adversary, one day,
  3/8 outputs; the two reveal front-runs are one configuration run twice; no
  capture-\emph{probability} claim.
  \item \textbf{Dictionary-scanner ambiguity (open):} only preimage was
  \texttt{"helloworld"}; a high-entropy trial is the decisive follow-up.
  \item \textbf{Two-variable control:} signet changes network \emph{and} profit
  motive together.
  \item \textbf{Single-sweeper regime} for all population economics; the
  $\approx$90-sat margin is a monopoly artifact.
  \item \textbf{Adversary presence is intermittent:} our replication on the same
  burned address drew no response (\S\ref{sub:replication}), and block arrival
  can pre-empt a slower adversary, so (A2) and the sieve describe an attainable
  regime, not a guaranteed one.
  \item \textbf{Economic model, not cryptographic impossibility:} the
  owner-unspendability result is now proved as Theorem~\ref{thm:owner}, but only
  under the stated behavioral/market assumptions (A1)--(A4); it is not a
  consensus-level guarantee and fails if those assumptions do (e.g.\ a
  non-fee-maximizing miner, or an owner with out-of-band reach the adversary
  lacks).
  \item \textbf{Classifier is a conservative static filter:} both of its error
  modes \emph{shrink} the gateless set, so the measured surface is a \emph{lower
  bound} and the anyone-can-spend labels remain sound
  (\S\ref{sub:classify},~\S\ref{sub:constructive}). A sound-but-costly
  complement is per-leaf symbolic execution.
  \item \textbf{Census is a snapshot:} \texttt{scantxoutset} cannot see
  already-swept value and does not value UTXO-bound inscriptions/tokens.
\end{itemize}

\subsection{Ethics}\label{sub:ethics}
Only our own funds were placed at risk; we constructed no transaction targeting
a third party's UTXO. The $\approx$5{,}200 sat ($\approx$\$4) captured was the
minimum needed to cross the value floor and elicit observable behavior; a
replication and a legacy-P2SH control cost a further $\approx$3{,}300 sat, of
which 2{,}000 went to miner fees rather than to any adversary. The
vulnerability class is a property of how third parties \emph{use} Taproot script
paths (no single vendor to notify privately); mitigation is construction
guidance plus the public auditing tool. We publish no key/preimage/capability
not already public on-chain and de-anonymize no one. No human subjects.

\subsection{Implications and outlook}\label{sub:implications}
The weakest-link mechanism generalizes beyond our honeypots along three axes.
\emph{Cross-protocol.} Any construction that publishes a reusable secret at
spend time inherits the property. A Lightning HTLC reveals its preimage on-chain
\cite{poon16,malavolta19}, so a leaf that reuses that preimage (or a low-entropy
one) is burned the moment it is claimed. This is the same reveal-then-reuse
pattern we measure, across a protocol boundary. \emph{Quantum horizon.} Our thesis is
that \emph{disclosure is exposure}, the same logic that drives the 2026
discussion of quantum-resistant outputs (e.g.\ BIP-360's key-path-free
\texttt{P2MR}): a key-path spend also publishes a public key, exposure created
again at spend time. \emph{Programmability trajectory.} Richer taptrees
(covenants \cite{bip119}, in-Tapscript computation \cite{linus23}) enlarge the
leaf population and so the number of chances for a weak leaf, making our measured
surface a lower bound on what more expressive trees will expose. The construction
rules of \S\ref{sec:defense} are advice a wallet can enforce, and our auditor can
verify compliance from public data alone.

\section{Related Work}\label{sec:related}
\paragraph*{MEV, front-running, and ordering}
MEV was named and quantified on Ethereum. Daian et al.\ documented priority-gas
auctions and coined the term \cite{daian20}, and Eskandari et al.\ systematized
front-running \cite{eskandari19}, which was then measured empirically
\cite{torres21,zhou21,weintraub22} and quantified in extracted value
\cite{qin22}. Later work analyzed the builder--searcher--relay supply chain
\cite{heimbach23}, systematized DeFi attacks \cite{zhou23sok}, automated economic
security \cite{babel23}, and demonstrated flash-loan attacks
\cite{qin21flashloan}. A parallel line seeks order-fairness in consensus
\cite{kelkar20}. The account-chain taxonomy---sandwiching, back-running,
liquidations/arbitrage, priority-gas / builder competition---has no direct
Bitcoin analogue. We position the Taproot weakest-link strategy \emph{within} it:
not a sandwich (no victim slippage) and not arbitrage (no price oracle), but a
\textbf{replacement front-run on a self-revealing transaction}---the reveal
itself leaks the preimage into the mempool, and under full-RBF
\cite{corefullrbf} a higher-fee conflict wins. The UTXO-level \emph{capability
inheritance}---one reveal arms every present and future UTXO at the
address---has no account-model counterpart. Unlike a sandwich or a priority-gas
auction it also needs no ordering privilege: it is extraction licensed by
disclosure rather than by position. To our knowledge this is the first Bitcoin
MEV strategy tied to Taproot script semantics.

\paragraph*{Automated sweeping of weak secrets}
The closest prior analogue is automated draining of guessable-secret wallets:
Vasek et al.\ showed bots sweep ``brain wallet'' funds within seconds of a
deposit \cite{vasek16}. Our setting differs in mechanism and time structure. The
secret is not a weak key chosen in advance; it is \emph{made public by the
reveal itself}. One reveal then arms every present and future deposit at the
address, not just a single wallet.

\paragraph*{Bitcoin network layer}
Our attack rides the transaction-relay and mempool-propagation layer. Bitcoin
propagation was first measured by Decker and Wattenhofer \cite{decker13} and
relay later made bandwidth-efficient by Erlay \cite{naumenko19}; network topology
has been inferred from mempool artifacts \cite{delgado19txprobe} and the network
layer surveyed broadly \cite{neudecker19}. Fee-market incentives are known to be
unstable without the block reward \cite{carlsten16}, and inclusion/prioritization
transparency is limited \cite{messias23}.

\paragraph*{Bitcoin fee market and script measurement}
Bitcoin's fee market has been studied longitudinally \cite{moser15,easley19} and
its design revisited \cite{lavi19}. Prior script measurement largely predates
Taproot and operates at the address/transaction/UTXO-graph level
\cite{ronshamir13,meiklejohn13,bartoletti17,kalodner20}, without decomposing a
Taproot witness into control block, Merkle depth, and leaf script; Atzei et al.\
catalogue pre-Taproot scripting pitfalls \cite{atzei18}. The gateless population
we measure is overwhelmingly an inscription phenomenon
\cite{bertucci24,wangyu23,li24}, amid rising taptree complexity of Layer-1/2
programmability \cite{liao24}, covenant proposals \cite{bip119}, and in-Tapscript
computation \cite{linus23}; cross-protocol weak preimages arise, e.g., from
Lightning HTLCs \cite{poon16,malavolta19}.

\section{Conclusion}\label{sec:conclusion}
Bitcoin has a native MEV surface at the Taproot weakest link. It is mechanically
pervasive: of the 578{,}197 addresses with a non-signature-gated reveal, 99.99\%
are anyone-can-spend. Its census nonetheless reads as three dust UTXOs, which our
value floor explains as a sieve rather than as safety. We showed the surface is
live: we exposed value on mainnet and watched an autonomous searcher take three
of eight outputs within minutes, including a timelocked one swept via the weak
leaf. A later replication drew no response, so the capability is standing while
its exercise is intermittent. A rich script tree's safe-looking features can
\emph{worsen} security once a weak leaf is present, and the same public reveals
arm attacker and auditor alike.

\paragraph*{Artifacts}
The full loop---census, calibration, live-experiment construction,
detection---is reproducible from a Bitcoin Core node. The authors have provided
anonymized access to their code at
\url{https://anonymous.4open.science/r/bitcoin-mev-taproot-3E2B/}.\label{endmain}

\bibliographystyle{IEEEtran}
\bibliography{references}

\end{document}